\documentclass[11pt,a4paper]{article}
\usepackage[T1]{fontenc}
\usepackage{lmodern,amsmath,amssymb,amsthm,booktabs,microtype}
\usepackage[margin=25mm]{geometry}
\usepackage[hidelinks]{hyperref}
\hypersetup{pdftitle={A Sharp Bhattacharyya Entropy Inequality for Binary Linear Codes}}
\usepackage{xurl,needspace}
\newcommand{\E}{\mathbb E}
\newcommand{\F}{\mathbb F_2}
\newcommand{\BEC}{\operatorname{BEC}}
\newcommand{\BSC}{\operatorname{BSC}}

\newtheorem{theorem}{Theorem}
\newtheorem{lemma}{Lemma}
\newtheorem{corollary}{Corollary}
\newtheorem{proposition}{Proposition}
\title{A Sharp Bhattacharyya Entropy Inequality\\for Binary Linear Codes}
\newcommand{\authoremail}[1]{\href{mailto:#1}{\nolinkurl{#1}}}
\author{Hamed Hassani\thanks{University of Pennsylvania, Philadelphia, USA. \authoremail{hassani@seas.upenn.edu}}\quad
  Shrinivas Kudekar\thanks{\authoremail{kudekar@gmail.com}}\quad
  Marco Mondelli\thanks{Institute of Science and Technology Austria (ISTA), Klosterneuburg, Austria. \authoremail{marco.mondelli@ist.ac.at}}\quad
  R\"udiger Urbanke\thanks{EPFL, Lausanne, Switzerland. \authoremail{ruediger.urbanke@epfl.ch}}}
\date{}
\begin{document}
\maketitle

\begin{abstract}
Send a uniform word from a finite binary linear code through a binary-input
memoryless symmetric channel $W$ with Bhattacharyya parameter $Z(W)$. Replacing
$W$ by the erasure channel with erasure probability $Z(W)$ can only
increase the conditional entropy and the optimal block error probability.
Thus every family of binary linear codes of limiting rate $0<R<1$ that
achieves capacity on the erasure channel under block decoding has vanishing
block error on $W$ if $Z(W)<1-R$. This threshold is sharp. We construct
one such family whose block error tends to one uniformly over all $W$ with
$Z(W)\ge1-R$. More generally, at every R\'enyi order $0<\alpha\le\infty$,
the conditional entropy lies between its values on two erasure channels.
One fair bit and long repetition codes show that both bounds are sharp.
\end{abstract}

\section{Introduction}

On the binary erasure channel, the receiver knows which bits are missing.
Some families of binary linear codes, including Reed--Muller codes, achieve
capacity on this channel~\cite{bec}. What does that fact alone tell us
about their ability to correct errors when the receiver does not know
which bits are wrong?

Our answer comes from a comparison at every block length. Let $W$ be a
binary-input memoryless symmetric channel, a \emph{symmetric channel} for
short, with Bhattacharyya parameter $Z(W)$. Take a uniform word from any
finite binary linear code. Replacing $W$ by the erasure channel with erasure
probability $Z(W)$ can only increase the conditional Shannon entropy and the
optimal block error probability. Thus every family of limiting rate $R$ that
achieves capacity on the erasure channel under block decoding has vanishing
block error on $W$ if $Z(W)<1-R$. For each $0<R<1$, we construct one such
family whose block error tends to one on every $W$ with $Z(W)\ge1-R$.

\paragraph{What was known.}
For belief propagation on a tree, the erasure channel gives the largest
Bhattacharyya parameter for each bit among symmetric channels with the
same $Z(W)$. The parameters multiply at variable nodes. At check nodes
they are largest for erasure messages~\cite[Chapter~4]{mct}.
Khandekar and McEliece used this fact for low-density parity-check
ensembles. In the density-evolution limit, if belief propagation succeeds
on the erasure channel with erasure probability $Z(W)$, it also succeeds
on $W$~\cite{khandekar-mceliece}.

Ar{\i}kan's comparison for one polarization step~\cite[Proposition~5]{arikan}
allows polar codes designed for the erasure channel with erasure
probability $Z(W)$ to operate on $W$ at rates up to $1-Z(W)$ under
successive cancellation decoding~\cite{hku}.

For the binary symmetric channel with flip probability $p$, Abbe and
Wigderson proved that their explicit polar code family has vanishing
block error at limiting rate $1-2\sqrt{p(1-p)}$~\cite[Theorem~4]{aw}.
They also asked what rates on this channel follow from erasure performance
alone~\cite[Sections~IV-C and~VII]{aw}.

For general linear codes and optimal decoding, the previous guarantee
was the cutoff rate $1-\log_2(1+Z(W))$. H\k{a}z\l{}a, Samorodnitsky,
and Sberlo~\cite{hss} and Abawonse, H\k{a}z\l{}a, and
O'Donnell~\cite[Corollary~45]{aho} obtained this guarantee using
Samorodnitsky's inequalities for noisy functions~\cite{sam-entropy,sam-lq}.
Their results require an additional assumption on the minimum distance
($d_{\min}=\omega(\log n)$) or on the erasure block error ($o(1/n)$).
At rate one half the cutoff rate allows about $4.49\%$ flips.
A related line of work obtains list-decoding guarantees for bit flips,
again for codes that achieve capacity on the erasure
channel~\cite{hazla-list,kyh-capable}.

\paragraph{What is new.}
Let $X$ be uniform on a finite binary linear code $C\subseteq\F^n$.
Send its bits independently through $W$ and call the output $Y$.
Write $H_C(W)$ for the conditional Shannon entropy of $X$ given $Y$,
and $P_C(W)$ for the error probability of the best decoder.
Write $\BEC(u)$ for the binary erasure channel that erases each bit with
probability $u$. Then
\begin{equation}\label{eq:two-cases}
 H_C(W)\le H_C\bigl(\BEC(Z(W))\bigr)
 \qquad\text{and}\qquad
 P_C(W)\le P_C\bigl(\BEC(Z(W))\bigr).
\end{equation}
Here $Z(W)=\sum_y\sqrt{W(y\mid0)W(y\mid1)}$ measures how much the two
output laws overlap. On $\BEC(u)$ it equals $u$. So among symmetric
channels with a given Bhattacharyya parameter, the erasure channel is the
worst for every binary linear code.\footnote{Erez, Ordentlich, and Shamai
give a related lower bound on mutual information for a channel with flip
probability $0<p<1/2$. They compare with erasure probability $4p(1-p)$ and
multiply the erasure mutual information by $(1-h_2(p))/(1-2p)^2$, where
$h_2$ is binary entropy~\cite[Theorem~1]{eos}. Their bound is tight for a
single bit. Our bound gives the exact exponential rate of decay of the
conditional entropy for repetition codes.} For example, a channel that
flips bits with probability $0.1$ has $Z(W)=0.6$. Every binary linear code
therefore leaves at most as much uncertainty on this channel as on $60\%$
erasures. For families of codes these inequalities raise the guaranteed
rate from the cutoff rate to $1-Z(W)$, which is strictly higher for
$0<Z(W)<1$.

\paragraph{All orders at once.}
Both inequalities are cases of one theorem.
On $\BEC(u)$ the visible bits leave a set of equally likely
codewords. If there are $2^j$ of them, then $j$ bits remain unknown and the
best decoder succeeds with probability $2^{-j}$. On $W$ the posterior
probabilities $\pi_Y(c)=\Pr(X=c\mid Y)$ can differ from word to word.
Arimoto's conditional entropy measures the uncertainty in this
posterior~\cite{arimoto}. For $0<\alpha<\infty$, $\alpha\ne1$, it is
\[
 H_\alpha(C;W)=\frac{\alpha}{1-\alpha}\log_2
 \E_Y\!\left[\Bigl(\sum_{c\in C}\pi_Y(c)^\alpha\Bigr)^{1/\alpha}\right].
\]
At order one the limit is the Shannon entropy $H_C(W)$.
At order infinity only the largest posterior probability matters. Its average
is the success probability of the best decoder. Thus
$H_\infty(C;W)=-\log_2(1-P_C(W))$.

We compare $W$ with two erasure channels. The first has the
\emph{one-bit erasure probability} $e_\alpha(W)$. It is chosen so that one
fair bit has the same conditional entropy of order $\alpha$ on
$\BEC(e_\alpha(W))$ as on $W$. For finite $\alpha\ne1$, Bayes' rule gives
$\tfrac12\sum_y(W(y\mid0)^\alpha+W(y\mid1)^\alpha)^{1/\alpha}$ for the quantity inside the logarithm on $W$.
On $\BEC(e)$ this quantity is $(1-e)+e\,2^{1/\alpha-1}$, since the bit is either known or fair. Equating the two gives
\[
 e_\alpha(W)=\frac{\tfrac12\sum_y\bigl(W(y\mid0)^\alpha
      +W(y\mid1)^\alpha\bigr)^{1/\alpha}-1}{2^{1/\alpha-1}-1}.
\]
For Shannon entropy this gives
$e_1(W)=1-\operatorname{cap}(W)$, where $\operatorname{cap}(W)$ is the
capacity of $W$ in bits per use. For block error it gives
$e_\infty(W)=2p_{\rm bit}(W)$, where $p_{\rm bit}(W)$ is the optimal error
probability of one fair uncoded bit. The second erasure probability
depends on the overlap of the two output laws. For $0<\alpha<1$, let
\[
 B_\alpha(W)=\sum_y W(y\mid0)^{1-\alpha}W(y\mid1)^\alpha,
 \qquad Z(W)=B_{1/2}(W).
\]
For a general output space, replace the sums over $y$ by integrals with
respect to $\nu=P_0+P_1$ and $W(y\mid b)$ by the density $\varphi_b=dP_b/d\nu$.
Here $P_b$ is the output law for input $b$. Symmetry means that an
involution of the output space exchanges $P_0$ and $P_1$.

The decoding results below use only~\eqref{eq:row-one} of the following
theorem, that is, the orders $1/2\le\alpha\le\infty$. We nevertheless
state the theorem for all orders.

\begin{theorem}[Sharp erasure bounds]\label{thm:comparison}
Let $C$ be a finite binary linear code. Send each coordinate independently
through $W$. Then
\begin{subequations}\label{eq:rows}
\begin{align}
 H_\alpha\!\left(C;\BEC(e_\alpha(W))\right)
 &\le H_\alpha(C;W)\le H_\alpha\!\left(C;\BEC(Z(W))\right)
 &&\text{if } \tfrac12\le\alpha\le\infty,\label{eq:row-one}\\[3pt]
 H_\alpha\!\left(C;\BEC(B_\alpha(W))\right)
 &\le H_\alpha(C;W)\le H_\alpha\!\left(C;\BEC(e_\alpha(W))\right)
 &&\text{if } \tfrac13\le\alpha<\tfrac12,\label{eq:row-two}\\[3pt]
 H_\alpha\!\left(C;\BEC(e_\alpha(W))\right)
 &\le H_\alpha(C;W)\le H_\alpha\!\left(C;\BEC(B_\alpha(W))\right)
 &&\text{if } 0<\alpha<\tfrac13.\label{eq:row-three}
\end{align}
\end{subequations}
At $\alpha=1/2$ and $\alpha=1/3$, both inequalities are equalities.

At $\alpha=\infty$, \eqref{eq:row-one} gives the block-error bounds
\begin{equation}\label{eq:block-comparison}
 P_C\!\left(\BEC(2p_{\rm bit}(W))\right)
 \le P_C(W)\le P_C\!\left(\BEC(Z(W))\right).
\end{equation}

For each fixed $W$ and $\alpha$, increasing the erasure probability on
the left makes the lower bound false for some finite linear code.
Decreasing the erasure probability on the right makes the upper bound
false for some finite linear code.

The same bounds hold when coordinate $i$ uses its own independent
symmetric channel $W_i$. In that case, each erasure probability is
computed from the corresponding $W_i$.
\end{theorem}

The right-hand inequality in~\eqref{eq:row-one} is the main result.
At orders one and infinity it gives the two inequalities
in~\eqref{eq:two-cases}. The lower block-error bound
in~\eqref{eq:block-comparison} has a direct explanation. The common part
of the two output laws has mass $2p_{\rm bit}(W)$, so the output of $W$
can be generated from $\BEC(2p_{\rm bit}(W))$.

Only the right-hand inequality in~\eqref{eq:row-one} needs linearity in
general. At order $1/2$ the equality holds for every input distribution on
binary words. For one fair bit the right-hand inequality was known at
every order. At order one
it reads $1-\operatorname{cap}(W)\le Z(W)$~\cite[Proposition~11]{arikan}.
For the other orders see~\cite[Corollary~3]{alsan}. All other bounds hold for
every distribution on binary words. Those at $e_\alpha(W)$ come from
known one-bit comparisons. At order one this is the classical comparison
at equal capacity~\cite[Corollary~2]{geng}. At the other orders we apply
Hirche's comparison one coordinate at a time~\cite{hirche}. Those at
$B_\alpha(W)$ for $\alpha<1/2$ follow from a similar argument.

For a nonlinear code both inequalities in~\eqref{eq:two-cases} can fail.
Choose uniformly among the 32 binary words of length 32 with a single one.
At $10\%$ flips the conditional entropy is about $2.631$ bits and the
optimal block error is about $0.7283$. On $\BEC(0.6)$, which has the
same Bhattacharyya parameter, the two values are about $2.567$ bits and
$0.5688$.\footnote{On the channel that flips bits, a
position received as one is 81 times as likely to hold the transmitted one
as a position received as zero. On the erasure channel, if the one is erased,
its position is uniform over the erased positions.}

Which codes determine these erasure probabilities? A single fair bit gives
equality at $e_\alpha(W)$ by definition. To understand the
other side, send the same bit $d$ times.
On $\BEC(u)$ the bit is lost only if all $d$ copies are erased, an event of
probability $u^d$. The $d$th root of its entropy therefore tends to $u$.
On $W$ the same limit is $Z(W)$ for $\alpha\ge1/2$ and $B_\alpha(W)$ for
$\alpha<1/2$ (Proposition~\ref{prop:finite-sharpness}). Any improvement
on this side would fail for a sufficiently long repetition code.
As the order changes, the one-bit erasure probability can give either the
lower or the upper bound. At orders $1/2$ and $1/3$ the two erasure
probabilities coincide, so one erasure channel gives the exact entropy for
every linear code. At order $1/2$ this entropy is
$\log_2\sum_{c\in C}Z(W)^{\operatorname{wt}(c)}$, where
$\operatorname{wt}(c)$ is the number of ones in $c$. So at this order only
the weight enumerator of the code and $Z(W)$ matter.

\paragraph{From erasures to decoding errors.}
If the erasures leave $2^j$ possible words, the conditional block error is
$1-2^{-j}\le(2^j-1)/2$. Here $2^j-1$ is the number of nonzero
codewords supported on the erased set. Taking expectations gives the
following refinement of the classical union bound.
\[
 P_C(W)\le P_C(\BEC(z))\le\tfrac12\sum_{c\in C\setminus\{0\}}z^{\operatorname{wt}(c)},
 \qquad z=Z(W).
\]
For a family that achieves capacity on the erasure channel, the middle
term tends to zero if $z<1-R$. For the binary symmetric channel $\BSC(p)$
with flip probability $0\le p\le1/2$, the Bhattacharyya parameter is
$z(p)=2\sqrt{p(1-p)}$. At rate one half this guarantees
reliable decoding below $(2-\sqrt3)/4$, about $6.70\%$ flips. Shannon
capacity allows suitably chosen codes of this rate to reach about $11.0\%$.
Theorem~\ref{thm:threshold} uses repetition blocks to show that the
guarantee from erasure capacity alone is sharp. Corollary~\ref{cor:bit-transfer}
gives a corresponding guarantee for average bit error.

\paragraph{Outline.}
Section~\ref{sec:entropy-proof} proves Theorem~\ref{thm:comparison}. For
the right-hand inequality in~\eqref{eq:row-one}, the proof moves from a
channel that flips bits to the
erasure channel along a path. Along the path more bits are revealed and the
other bits become noisier, so that the Bhattacharyya parameter of each
coordinate stays fixed. Linearity is used once, to show that the
uncertainty can only grow along the path. The proof thus combines an
interpolation path with a correlation inequality, two tools used earlier
for low-density parity-check codes~\cite{macris}.
Section~\ref{sec:threshold}
proves the decoding threshold and treats bit errors.

\section{Proof of the erasure bounds}\label{sec:entropy-proof}

We prove the upper bound in~\eqref{eq:row-one} in two steps.
First we compute the derivative of a moment as we move from flips
to erasures. Then we use linearity to determine its sign.

For finite $\alpha>0$, put $q=1/\alpha$. We work with the moment
\[
 M_q(C;W)=\E_Y\!\left[\Bigl(\sum_{c\in C}\pi_Y(c)^{1/q}\Bigr)^q\right],
 \qquad H_{1/q}(C;W)=\frac{\log_2 M_q(C;W)}{q-1}\quad(q\ne1).
\]
On a BEC let $J(E)$ be the dimension of the subcode supported on the erased
set $E$. Each observation leaves $2^{J(E)}$ equally likely words, so
$M_q=\E[2^{(q-1)J(E)}]$, $H_C=\E[J(E)]$, and $P_C=1-\E[2^{-J(E)}]$.
For $q=2$ the moment is the expected number of codewords supported on $E$.
On $\BEC(u)$ it equals $\sum_{c\in C}u^{\operatorname{wt}(c)}$.

\subsection{From flips to erasures}\label{sec:path}

Fix $0<q\le2$, $q\ne1$. Start with independent channels $\BSC(p_i)$,
where $0<p_i<1/2$. As time passes, we reveal more bits and make the
remaining reads noisier. The receiver knows which bits we reveal.

At coordinate $i$ let $u_i$ be the probability of a correct noisy read
and $v_i$ the probability of an incorrect noisy read. With the remaining
probability $1-u_i-v_i$ we reveal the bit. We make these choices
independently across coordinates. At time $t\ge0$ set
\[
 \ell_i=e^{-t}\ln\frac{1-p_i}{p_i},\qquad
 u_i=\frac{z(p_i)}2 e^{\ell_i/2},\qquad
 v_i=\frac{z(p_i)}2 e^{-\ell_i/2}.
\]
The log odds $\ell_i=\ln(u_i/v_i)$ decrease at the same relative rate
for all $i$. This gives exactly the weights needed in Lemma~\ref{lem:sign}.
The Bhattacharyya parameter $2\sqrt{u_iv_i}=z(p_i)$ stays fixed.

Initially $(u_i,v_i)=(1-p_i,p_i)$. As $t\to\infty$, their sum decreases
to $z(p_i)$ and their difference tends to zero. A noisy read then gives
no information, so the limiting channel is equivalent to $\BEC(z(p_i))$.

Denote the output by $(T,y)$, where $T$ is the set of noisy reads and
$y$ contains all the received bits. Write $P_t(x,T,y)$ for the joint
probability of input $x$ and output $(T,y)$. By Bayes' rule the posterior
normalizing factor cancels. The moment along the path is therefore
\[
 F(t)=\sum_{T,y}m(T,y),\qquad
 m(T,y)=\left(\sum_{x\in C}P_t(x,T,y)^{1/q}\right)^q.
\]
Here and below we omit outputs of probability zero. For each output,
normalize the summands inside the parentheses to a probability law
$\mu$ on the noise patterns $w=x+y$. For $i\in T$ write
\[
 U_i=\mu(w_i=0)-\mu(w_i=1),\qquad
 \eta_q(u)=\left(\frac{1+u}{2}\right)^q-
           \left(\frac{1-u}{2}\right)^q.
\]
The bias $U_i$ is negative if a flip is more likely than no flip under
$\mu$. Both $\mu$ and $U_i$ depend on $(T,y)$.

\begin{lemma}[Derivative along the path]\label{lem:derivative}
For $t>0$,
\begin{equation}\label{eq:moment-derivative}
 F'(t)=\frac12\sum_{T,y}m(T,y)
          \sum_{i\in T}\ell_i\bigl(\eta_q(U_i)-U_i\bigr).
\end{equation}
\end{lemma}

\begin{proof}
By the chain rule we can vary one channel at a time and add the
derivatives. Vary channel $i$ and fix a possible value $a$ of the
other outputs $A$. Group the words by bit $i$ and put
\[
 \lambda_b=\sum_{x:x_i=b}\Pr(X=x,A=a)^{1/q},
 \qquad b=0,1.
\]
Hold these two numbers fixed and suppress the index $i$ on $u,v,\ell$.
A noisy read $b$ contributes
\[
 m_b=\bigl(\lambda_b u^{1/q}+\lambda_{1-b}v^{1/q}\bigr)^q.
\]
Denote the noise bias $U_i$ for this read by $U^{(b)}$. The two terms
inside the parentheses correspond to a correct and an incorrect read.
Dividing them by $m_b^{1/q}$ gives $(1+U^{(b)})/2$ and $(1-U^{(b)})/2$.
Since $\dot u=-\ell u/2$ and $\dot v=\ell v/2$,
\[
 \dot m_b=-\frac{\ell}{2}m_b U^{(b)},\qquad
 m_b\eta_q(U^{(b)})=u\lambda_b^q-v\lambda_{1-b}^q.
\]
The two perfect reads together contribute
$(1-u-v)(\lambda_0^q+\lambda_1^q)$. Their derivative is
\[
 \frac{\ell}{2}(u-v)(\lambda_0^q+\lambda_1^q)
 =\frac{\ell}{2}\sum_{b=0}^1m_b\eta_q(U^{(b)}).
\]
Adding the derivatives gives the difference
$\eta_q(U^{(b)})-U^{(b)}$ for each noisy read. Sum over $a$ and $i$ to
obtain~\eqref{eq:moment-derivative}.
\end{proof}

\subsection{The sign of the derivative}\label{sec:one-flip}

When $q=2$, $\eta_2(u)=u$ and the derivative vanishes. For the other
orders a single coordinate can contribute with either sign. Linearity
lets us control the sum for each output separately.

\begin{lemma}[Sign of the weighted sum]\label{lem:sign}
For every possible output $(T,y)$,
\begin{equation}\label{eq:moment-sign}
 (q-1)\sum_{i\in T}\ell_i\bigl(\eta_q(U_i)-U_i\bigr)\ge0 .
\end{equation}
\end{lemma}

\begin{proof}
Fix $(T,y)$. The possible noise patterns are the words $w$ in $y+C$
that vanish outside $T$. Since the input is uniform and $v_i/u_i=e^{-\ell_i}$,
\[
 \mu(w)\propto\exp\left(-\frac1q\sum_{i\in T}\ell_i w_i\right).
\]
For any codeword $c$ supported on $T$, translation by $c$ permutes
these patterns. It flips $w_i$ precisely where $c_i=1$. Nonnegativity
of relative entropy in nats gives
\[
 0\le D(\mu\Vert\mu(\cdot+c))
 =\E_{w\sim\mu}\ln\frac{\mu(w)}{\mu(w+c)}
 =\frac1q\sum_{i:c_i=1}\ell_i U_i .
\]

To produce odd powers of the biases, take $2j$ independent draws
from $\mu$ and let $c$ be their sum modulo two. Since all the draws
belong to $y+C$, their even sum belongs to $C$ and is supported on $T$.
For $i\in T$, the sign $(-1)^{c_i}$ is the product of $2j$
independent signs of mean $U_i$. Thus $2\Pr(c_i=1)=1-U_i^{2j}$.
Averaging the relative entropy bound over $c$ gives
\begin{equation}\label{eq:odd-powers}
 \sum_{i\in T}\ell_i\bigl(U_i-U_i^{2j+1}\bigr)\ge0
 \qquad(j\ge1).
\end{equation}

In the binomial expansion of $\eta_q$ the even powers cancel.
Since $\eta_q(1)=1$, the remaining coefficients sum to one. Hence
\[
 \eta_q(u)-u
 =-2^{1-q}\sum_{j\ge1}\binom{q}{2j+1}(u-u^{2j+1}),
 \qquad -1\le u\le1,
\]
with absolute convergence. For $0<q<2$, $q\ne1$, each coefficient
$-2^{1-q}\binom{q}{2j+1}$ has the sign of $q-1$. At $q=2$ all vanish.
Substituting $u=U_i$, multiplying by $\ell_i$ and summing over $i\in T$
now gives~\eqref{eq:moment-sign} by~\eqref{eq:odd-powers}.
\end{proof}

\begin{proposition}[Comparison on BSCs]\label{prop:bsc}
The right-hand inequality in~\eqref{eq:row-one} holds when each coordinate
$i$ uses a channel $\BSC(p_i)$. The erasure probabilities on the right are
then $z(p_i)$, and equality holds at $\alpha=1/2$.
\end{proposition}

\begin{proof}
Lemmas~\ref{lem:derivative} and~\ref{lem:sign} give $(q-1)F'(t)\ge0$.
Thus the entropy $\log_2 F(t)/(q-1)$ is nondecreasing. Comparing the
endpoints proves the bound. At $q=2$ we have $\eta_2(u)=u$, so the
entropy is constant. The proof of Lemma~\ref{lem:derivative} uses
neither linearity nor a uniform input. Thus equality at $q=2$ holds
for every distribution on binary words. Continuity gives the cases
$p_i=0,1/2$ and the orders $\alpha=1,\infty$.
\end{proof}

\paragraph{General symmetric channels.}
Consider one use of a symmetric channel $W$. Under a fair input,
record the more likely bit $D$, breaking ties with a fair coin, and
the posterior probability $\Pi$ that this decision is wrong. In the
notation of Section~1, $\Pi=\min(\varphi_0,\varphi_1)$. Thus $D$ gives
the preferred bit and $\Pi$ gives its reliability; together they
determine the likelihood ratio. By symmetry, exchanging the input
bits exchanges the two decisions but preserves $\Pi$. Hence $\Pi$
has the same law under either input. Given $\Pi=p$, the error
probability is the same under either input and equals $p$. In other
words, the receiver sees the label $p$ and the output of $\BSC(p)$.

For a codeword, condition on the labels $\Pi_i=p_i$ at all coordinates.
The labels are independent of the word, and memorylessness gives
independent channels $\BSC(p_i)$ for the decisions. We may therefore
apply Proposition~\ref{prop:bsc} to the whole code, with erasure
probability $z(p_i)$ at coordinate $i$. Since the receiver sees the
labels, the unconditional moment is the average of the conditional
moments. For fixed $q\ne1$, the direction of the moment inequality
depends only on the sign of $q-1$, so averaging over the labels
preserves it. We take the logarithm after averaging.

On the erasure side, averaging gives independent erasures with probabilities
$\E[z(\Pi_i)]=Z(W_i)$, since for one channel the fair-input output
law is $\nu/2$ and $z(\Pi)=2\sqrt{\varphi_0\varphi_1}$. Once the
erasure locations and the surviving bits are known, the labels give
no further information about the word. This proves the right-hand
inequality in~\eqref{eq:row-one} for finite orders other than one.
Orders one and infinity follow by continuity.

\subsection{The remaining erasure bounds}\label{sec:remaining}

Take $q=1/\alpha>0$, $q\ne1$. On a symmetric channel a fair bit attains
the capacity of order $\alpha$ in the sense of Arimoto~\cite{arimoto}. Thus
$W$ and $\BEC(e_\alpha(W))$ have the same capacity of this order. We use
Hirche's one-use comparison of two such channels, which holds for every
binary input law~\cite[Corollaries~1--2 and Section~3.1]{hirche}: for one
bit, the entropy of order $\alpha$ on $\BEC(e_\alpha(W))$ is a lower bound on
the entropy on $W$ for $\alpha\ge1/2$ and $\alpha\le1/3$, and an upper
bound for $1/3\le\alpha\le1/2$. For general output spaces, apply
the one-use result given the BSC label $\Pi$ above. The moments average
over labels. Since the fair-bit erasure moment is
$1+(2^{q-1}-1)e$, the one-bit erasure probabilities also average.

This comparison extends from one bit to $n$-bit words, one coordinate at a
time. We use the same grouping as in Lemma~\ref{lem:derivative}.
For coordinate $i$, fix the other outputs $y_j$. Let $\varphi_{j,b}$ be
the output density for bit $b$ on coordinate $j$. For an input law
$P$ on binary words, group the likelihoods by the value of $x_i$. Write
\[
 \lambda_b=\sum_{x:x_i=b}\Big(P(x)\prod_{j\ne i} \varphi_{j,x_j}(y_j)\Big)^{1/q},
 \qquad b=0,1.
\]
The contribution to $M_q$ is
$\int(\lambda_0\varphi_{i,0}^{1/q}+\lambda_1\varphi_{i,1}^{1/q})^q\,d\nu_i$.
It equals $\lambda_0^q+\lambda_1^q$ times the one-bit moment for input
probabilities proportional to $\lambda_0^q,\lambda_1^q$, and is zero if both
vanish. Apply the one-bit
bound, integrate over the other outputs, and repeat for each coordinate.
Continuity gives orders one and infinity. This proves the inequalities at
$e_\alpha(W)$ in~\eqref{eq:row-one}--\eqref{eq:row-three}. In particular,
$e_\infty(W)=2p_{\rm bit}(W)$ since a fair bit erased with probability $e$
has optimal error $e/2$. This proves~\eqref{eq:block-comparison}.

For the bound at $B=B_\alpha(W)$ take $q=1/\alpha>2$. For one coordinate
write $f_b=\varphi_b^{1/q}$. For $\lambda_0,\lambda_1\ge0$ the moment difference is
\[
 \Delta(\lambda_0,\lambda_1)=\int(\lambda_0f_0+\lambda_1f_1)^q\,d\nu
   -(1-B)(\lambda_0^q+\lambda_1^q)-B(\lambda_0+\lambda_1)^q .
\]
It vanishes on both axes. Its mixed derivative divided by $q(q-1)$ is
$\int f_0f_1(\lambda_0f_0+\lambda_1f_1)^{q-2}\,d\nu
 -B(\lambda_0+\lambda_1)^{q-2}$.
Symmetry gives $\int f_0^{q-1}f_1\,d\nu=\int f_0f_1^{q-1}\,d\nu=B$.
For $2<q<3$ the exponent $q-2$ lies between zero and one. Jensen's
inequality at the weighted average
$(\lambda_0f_0+\lambda_1f_1)/(\lambda_0+\lambda_1)$ then makes the
derivative nonnegative. For $q>3$ the exponent exceeds one, and the sign is
reversed. For $q=3$ the derivative is zero. Integrating over
$[0,\lambda_0]\times[0,\lambda_1]$ gives the same sign for $\Delta$. So
$\BEC(B)$ gives a
lower bound on the moment, and hence on the entropy, for $2<q<3$, and an
upper bound for $q>3$. Replacing coordinates as above proves the bounds at
$B_\alpha(W)$ in~\eqref{eq:row-two} and~\eqref{eq:row-three}. At $q=3$ equality on one
fair bit gives $B_{1/3}(W)=e_{1/3}(W)$. Likewise $e_{1/2}(W)=Z(W)$
by the equality already proved at $q=2$.

\subsection{Why the erasure probabilities are sharp}\label{sec:sharp}

Send one fair bit through $d$ copies of $W$. The two output
laws have a common part. The following estimate controls its mass and
will also be used in Section~\ref{sec:threshold}.

\begin{lemma}[Overlap after repetition]\label{lem:overlap}
Write $\varphi_0,\varphi_1$ for the densities of $W$ with respect to $\nu=P_0+P_1$.
Let $\varphi_b^{(d)}(y)=\prod_{i=1}^d \varphi_b(y_i)$ be the density for a repeated bit $b$.
The common mass of the two output laws is
\[
 \kappa_d=\int\min\{\varphi_0^{(d)},\varphi_1^{(d)}\}\,d\nu^{\otimes d}.
\]
For every $d\ge1$ and every symmetric channel $W$ with $z=Z(W)\ge z_0>0$,
\[
 z^d e^{-C_{z_0}\sqrt d}\le\kappa_d\le z^d,
 \qquad C_{z_0}=\sqrt{2(1/z_0-1)}.
\]
The repeated channel is degraded from $\BEC(\kappa_d)$, meaning that
its output can be generated from the erasure channel's output.
\end{lemma}

\begin{proof}
The density $\sqrt{\varphi_0\varphi_1}/z$ defines a probability law $\gamma$.
Under $\gamma$ the log likelihood ratio $L=\ln(\varphi_0/\varphi_1)$ is finite. Its law is
symmetric about zero, since channel symmetry exchanges $\varphi_0$ and $\varphi_1$. Also
\[
 \E_\gamma[\cosh(L/2)]
 =\frac{1}{2z}\int_{\varphi_0\varphi_1>0}(\varphi_0+\varphi_1)\,d\nu\le \frac1z .
\]
Thus $\E_\gamma[L^2]\le 8(1/z_0-1)$, since $\cosh x\ge 1+x^2/2$.

Let $S_d=L_1+\cdots+L_d$ for independent copies of $L$ under $\gamma$.
Where both product densities are positive, the smaller one equals
their geometric mean times $e^{-|S_d|/2}$. Hence
\[
 \kappa_d=z^d\,\E[e^{-|S_d|/2}]\le z^d.
\]
Since $L$ has mean zero, $\E[S_d^2]=d\,\E_\gamma[L^2]$.
Jensen's inequality and Cauchy--Schwarz give
\[
 \E[e^{-|S_d|/2}]\ge e^{-\E|S_d|/2}
 \ge e^{-\sqrt{\E[S_d^2]}/2}\ge e^{-C_{z_0}\sqrt d}.
\]

To generate the output from $\BEC(\kappa_d)$, use the common part
when an erasure occurs. When the bit is revealed, use the remaining
part of its output law. Normalize each part to a probability law
whenever it has positive mass. This gives the required output law
for either bit.
\end{proof}

\noindent\emph{Remark.}
For even $d$, we obtain $\kappa_d\ge c_{z_0}z^d/\sqrt d$ for some
$c_{z_0}>0$ by using symmetry to replace the sum of the two independent
half-sums by their difference.
Chebyshev's inequality puts at least half the mass of $S_{d/2}$ in
$O_{z_0}(\sqrt d)$ disjoint unit intervals, so Cauchy--Schwarz gives
probability $\Omega_{z_0}(1/\sqrt d)$ that both half-sums fall in the
same interval and hence differ by at most one.
For odd $d$, we have $\kappa_d\ge\kappa_{d+1}$ since the decoder can
ignore the last observation. Since $z\ge z_0$ and $d+1\le2d$, the
bound extends to odd lengths with constant $c_{z_0}z_0/\sqrt{2}$.

\begin{proposition}[Sharpness for finite codes]\label{prop:finite-sharpness}
For the length-$d$ repetition code $D_d$ on a symmetric channel $W$,
\[
 \lim_{d\to\infty} H_\alpha(D_d;W)^{1/d}
 =\begin{cases}
 Z(W), & 1/2\le\alpha\le\infty,\\
 B_\alpha(W), & 0<\alpha<1/2.
 \end{cases}
 \qquad
 \lim_{d\to\infty}P_{D_d}(W)^{1/d}=Z(W).
\]
\end{proposition}
\begin{proof}
Write $z=Z(W)$. The optimal error for a fair repeated bit is $\kappa_d/2$.
For $z>0$, Lemma~\ref{lem:overlap} with $z_0=z$ gives
$z e^{-C_z/\sqrt d}\le\kappa_d^{1/d}\le z$.
Thus $P_{D_d}(W)^{1/d}\to z$. If $z=0$, the bit is known after one use.

On $\BEC(u)$ the repeated bit is lost only if all $d$ symbols are erased.
Thus its moment is $1+(2^{q-1}-1)u^d$. At every fixed order its entropy
has $d$th root tending to $u$, including at $q=0,1$ by the limiting formulas.
For $\alpha\ge1/2$ the right-hand inequality in~\eqref{eq:row-one} gives
the upper root limit.
For the lower limit use
$H_\alpha(D_d;W)\ge H_\infty(D_d;W)=-\log_2(1-\kappa_d/2)
\ge\kappa_d/(2\ln 2)$. This also settles $z=0$ by the upper bound.

Now let $q=1/\alpha>2$. For $\lambda_0,\lambda_1>0$, the ratio
\[
 \frac{(\lambda_0+\lambda_1)^q-\lambda_0^q-\lambda_1^q}
      {\lambda_0^{q-1}\lambda_1+\lambda_0\lambda_1^{q-1}}
\]
is bounded above and below by positive constants depending only on $q$.
It depends only on $\lambda_0/\lambda_1$, is continuous, and tends to $q$
at zero and infinity. Take $\lambda_0^q$ and $\lambda_1^q$ to be the two
product output densities for a repeated bit. Each term in the denominator integrates to $B_\alpha(W)^d$
by independence and symmetry. Half the integral of the numerator is
$M_q(D_d;W)-1$. Since $1\le M_q\le 2^{q-1}$, taking its logarithm gives
the same root limit $B_\alpha(W)$ for the entropy.
\end{proof}

One fair bit gives equality at $e_\alpha(W)$, and its entropy on
$\BEC(u)$ increases strictly with $u$. This proves sharpness on the
one-bit side. On the other side the erasure probability is $Z(W)$ for
$\alpha\ge1/2$ and $B_\alpha(W)$ for $\alpha<1/2$. By
Proposition~\ref{prop:finite-sharpness}, any improvement on that side
fails for all sufficiently long repetition codes. At order infinity
these conclusions apply to block error.

\section{The exact decoding threshold}\label{sec:threshold}

A family of limiting rate $R$ \emph{achieves capacity on the BEC} if
$P_{C_n}(\BEC(v))\to0$ for every fixed $v<1-R$ as the block length $n$ grows.

\begin{theorem}[The decoding threshold]\label{thm:threshold}
Fix $0<R<1$. Every family of binary linear codes of limiting rate $R$ that
achieves capacity on the BEC has vanishing block error on each symmetric
channel $W$ with $Z(W)<1-R$.

There is one such family whose block error tends to one uniformly over all
symmetric channels $W$ with $Z(W)\ge1-R$.
\end{theorem}

Table~\ref{tab:channels} gives the guarantee at rate one half.
\begin{table}[ht]
\centering
\caption{Guaranteed decoding at rate $1/2$. Here $z(p)=2\sqrt{p(1-p)}$ and
$0\le p\le 1/2$.}\label{tab:channels}
\begin{tabular}{@{}lll@{}}
\toprule
Channel & $Z(W)$ & Guaranteed range\\
\midrule
Erasure probability $\epsilon$ & $\epsilon$ & $\epsilon<1/2$\\
Flip probability $p$ & $z(p)$ & $p<(2-\sqrt3)/4$\\
$10\%$ erasures, flips on survivors & $0.1+0.9z(p)$
   & $p<(9-\sqrt{65})/18$\\
Gaussian noise, inputs $\pm1$ & $e^{-1/(2\sigma^2)}$
   & $\sigma^2<1/(2\ln2)$\\
\bottomrule
\end{tabular}
\end{table}
In the third row each bit is erased with probability $10\%$, and each
surviving bit is flipped with probability $p$. In general, erasure
probability $\epsilon$ and flip probability $p$ on the surviving bits give
$Z(W)=\epsilon+(1-\epsilon)z(p)$. The two flip thresholds are about
$6.70\%$ and $5.21\%$. Some families go further. Reed--Muller codes
achieve Shannon capacity on all these
channels~\cite{abbe-sandon,reeves-pfister}.

For the Gaussian example, send $+1$ or $-1$ and add $\mathcal N(0,\sigma^2)$
noise. The geometric mean of the two output densities is the noise density
times $e^{-1/(2\sigma^2)}$. Integrating gives the value of $Z(W)$ in the table.

\subsection{From erasures to block and bit errors}

If $z=Z(W)<1-R$, then $P_{C_n}(W)\le P_{C_n}(\BEC(z))\to0$
by~\eqref{eq:block-comparison}. This proves the first part of
Theorem~\ref{thm:threshold}.

\begin{corollary}[Average bit error]\label{cor:bit-transfer}
Let $C$ be a finite binary linear code and $W$ a symmetric channel. Write $\bar e_C(W)$ for the average over the $n$ coordinates of their
optimal bit error probabilities. For $z=Z(W)<v\le1$,
\[
              \bar e_C(W)\le\frac{\bar e_C(\BEC(v))}{v-z}.
\]
If a family of limiting rate $R$ has vanishing average bit error on each
$\BEC(v)$ with $v<1-R$, then its average bit error vanishes on each $W$
with $Z(W)<1-R$.
\end{corollary}
\begin{proof}
Erase each output of $W$ with probability $\epsilon=(v-z)/(1-z)$. Call the
resulting channel $W_\epsilon$. The receiver sees which outputs were erased, so
$Z(W_\epsilon)=\epsilon+(1-\epsilon)z=v$. Fix the mask and restore the missing outputs in coordinate order.
Let $I(\theta)$ denote the mutual information in one use of $W$ when the
input is one with probability $\theta$. If bit $i$ currently has posterior
probability $\theta$ of being one, restoring its output lowers the entropy
of the word by $I(\theta)$ bits in expectation. By concavity,
$I(\theta)\ge2\operatorname{cap}(W)\min(\theta,1-\theta)$, since
$I(0)=I(1)=0$ and $I(1/2)=\operatorname{cap}(W)$. Here
$\min(\theta,1-\theta)$ is the current error of the best guess of bit $i$.
Its mean is at least the optimal bit error with all outputs present, since
more outputs can only help. Each bit needs restoration with probability
$\epsilon$. Summing the entropy reductions gives
\[
 2\epsilon n\operatorname{cap}(W)\bar e_C(W)\le H_C(W_\epsilon)-H_C(W)
          \le H_C(\BEC(v))\le 2n\bar e_C(\BEC(v)).
\]
The second inequality uses the right-hand inequality in~\eqref{eq:row-one}
at order one. The last one
sums the marginal bit entropies. On a BEC each bit is either known or fair.
Applying~\eqref{eq:two-cases} to one fair bit gives $\operatorname{cap}(W)\ge1-z$.
Since $\epsilon(1-z)=v-z$, this proves the bound. For the family statement, choose
$v$ strictly between $z$ and $1-R$.
\end{proof}

\paragraph{Doubly transitive codes.}
At limiting rate $0<R<1$, every doubly transitive family of binary linear
codes has vanishing average bit error on each $\BEC(v)$ with
$v<1-R$~\cite[Theorem~20]{bec}.
Corollary~\ref{cor:bit-transfer} therefore gives vanishing average bit error
on every $W$ with $Z(W)<1-R$.

Parity-extended primitive narrow-sense binary BCH codes also have minimum
distance $\Omega(n/\log n)$~\cite{berlekamp,bec}. Their double transitivity
and this distance show that they achieve capacity on the
BEC~\cite[Theorems~21 and~30]{bec}. The bound following
Theorem~22 of~\cite{bec}, based on Tillich and Z\'emor~\cite{tz}, gives
$P_{C_n}(\BEC(v))\le\exp[-\Omega(n/\log n)]$ for each fixed $v<1-R$.
The block-error comparison~\eqref{eq:block-comparison} gives the same decay on each fixed $W$ with
$Z(W)<1-R$.

\subsection{One family that fails at and beyond the threshold}
\label{sec:universal-converse}

We prove the second part of Theorem~\ref{thm:threshold}. For any given
$g(n)\to\infty$, the family can be chosen with minimum distance at least
$n/g(n)$ and with entropy at most $e^{-n/g(n)}$ on each fixed $\BEC(v)$ with
$v<1-R$, for all sufficiently large lengths $n$ in the constructed sequence.

Fix $z_0=1-R$ and $0<u<z_0$. Repeat a bit $d$ times. On $\BEC(u)$ it is
lost with probability $u^d$. For every $W$ with $Z(W)\ge z_0$,
Lemma~\ref{lem:overlap} gives
\[
 \kappa_d\ge\tau,\qquad \tau=z_0^d e^{-C_{z_0}\sqrt d}.
\]
We can therefore generate the repeated output from $\BEC(\tau)$
by adding erasures to reach $\kappa_d$ and then applying the lemma.
Since $\tau^{1/d}\to z_0>u$, we have $u^d<\tau$ for all sufficiently
large $d$. We put the number of parity checks between the corresponding
expected numbers of lost bits.

\textbf{Step 1: choosing the checks.}
Choose $d$ large enough that $u^d<\tau$ and $d>1/R$.
The latter condition leaves room to raise the rate later.
Fix $u^d<\beta<\tau$ and repeat each of $m$ bits $d$ times.
Impose $m'=\lfloor\beta m\rfloor$ checks on the $m$ bits. Call the resulting
code $C_0$, of length $n=dm$.

For any $W$ above, a decoder with $m$ observations from $\BEC(\tau)$
can generate all the repeated outputs. Let $E$ be its set of erased
positions. At least $|E|-m'$ bits remain free after the checks. Since the
compatible words are equally likely, the chance of success is at most
\[
   \Pr(|E|<m(\beta+\tau)/2)+2^{m'-m(\beta+\tau)/2}.
\]
Both terms are exponentially small in $m$, uniformly over $W$ and the checks.

On $\BEC(u)$ the number of lost repeated bits is at most $m(\beta+u^d)/2$
except with exponentially small probability. Choose independent fair check
entries. Given the set $E$ of lost bits, each nonzero vector on $E$ passes
all checks with probability $2^{-m'}$. The chance of ambiguity is at most
$2^{|E|-m'}$, averaged over the checks. An ambiguity costs at most $m$ bits.
Thus $H_{C_0}(\BEC(u))$, the \emph{erasure entropy} at $u$, is exponentially
small in $m$ on average over the checks.

These checks can also give a distance bound. Take $0<\delta<1/2$ with
$h_2(\delta)<\min(\beta,z_0)$, where $h_2$ is binary entropy in bits.
At most $2^{mh_2(\delta)}$ binary vectors have weight at most $\delta m$.
Each nonzero one passes the checks with probability $2^{-m'}$. With
probability tending to one the minimum distance of $C_0$ exceeds $\delta n$.
By Markov's inequality some choice also has erasure entropy at most twice its mean.

\textbf{Step 2: raising the rate.}
Put $k=\lfloor Rn\rfloor$. Since $d>1/R$, we have $\dim C_0\le m\le k$.
Adjoin $k-\dim C_0$ independent uniform vectors in $\F^n$ to a basis of
$C_0$. Write $C$ for their joint span. At most $2^k$ combinations use a new
vector. Each is uniform. The chance that one has weight at most $\delta n$
is at most $2^{k-n+nh_2(\delta)}$. Outside this event $C$ has dimension $k$
and keeps the distance bound.

On $\BEC(u)$ the number $V$ of visible bits has mean $(1-u)n>Rn$.
It exceeds $k$ by a fixed fraction of $n$ except with exponentially small
probability. Given those positions, the chance of a new ambiguity is at
most $2^{k-V}$. This costs at most $n$ bits. Hence the expected erasure
entropy is exponentially small at fixed $u,d$. Again we can choose vectors
with both the distance and entropy bounds. On $W$, even a decoder told the
coset of $C_0$ has to decode $C_0$. Symmetry lets it remove a known coset
representative by relabeling the outputs. Thus the bound on success holds for $C$.

\textbf{Step 3: reaching the boundary.}
Choose $0<u_j\uparrow z_0$. At stage $j$ the construction gives arbitrarily
long codes with distance at least $\delta_j n$ for some $\delta_j>0$.
For some $c_j>0$ the erasure entropy at $u_j$ and the success probability
on every $W$ with $Z(W)\ge z_0$ are at most $e^{-c_j n}$. All choices are
independent of $W$.

Take one length $n_j$ per stage, strictly
increasing, with $c_j n_j\ge j$ and $1/g(n_j)\le\min(c_j,\delta_j)$.
The rates tend to $R$. Every fixed $v<z_0$ eventually satisfies $v<u_j$.
The erasure entropy at $v$ is then at most
$e^{-c_j n_j}\le\min\{e^{-j},e^{-n_j/g(n_j)}\}$, by monotonicity.
The block error at $v$ tends to zero since
$1-\E[2^{-J(E)}]\le(\ln 2)\,\E[J(E)]$. The success probability on every
$W$ with $Z(W)\ge z_0$ is at most $e^{-c_jn_j}\le e^{-j}$, and the distance
is at least $\delta_jn_j\ge n_j/g(n_j)$. This proves all claims, including
the boundary case $Z(W)=1-R$.

\paragraph{Scope of the threshold.}
The family of Section~\ref{sec:universal-converse} shows that no sublinear
distance requirement $d_{\min}\ge n/g(n)$ with $g(n)\to\infty$ raises the
threshold.
For bounds under a linear minimum distance, see Kougang-Yombi and
H\k{a}z\l{}a~\cite{kyh-distance}. Whether double transitivity guarantees
a higher threshold remains open.
It is also open whether the right-hand inequality in~\eqref{eq:row-one}
at order one holds for each bit separately: is the conditional entropy of
each bit on $W$ at most its value on $\BEC(Z(W))$? If so, the factor
$1/(v-z)$ in Corollary~\ref{cor:bit-transfer} can be removed.

\paragraph{Use of AI.}
Over several weeks, we worked with AI language models to develop and
refine the proofs in this paper. The models contributed substantially
to the arguments. We also drew on our own ideas and on helpful
suggestions from colleagues. We take full responsibility for the paper.

\end{document}